\documentclass[final,5p,times,twocolumn,authoryear]{elsarticle}
\usepackage{amssymb}

\usepackage{caption}
\usepackage{booktabs}
\usepackage{float}
\usepackage{xcolor}
\usepackage[colorlinks=true,
            linkcolor=blue,
            citecolor=blue,
            urlcolor=blue]{hyperref}

\journal{The Journal of Systems \& Software}

\begin{document}
\raggedbottom

\begin{frontmatter}

\title{Proposed ROI: A Novel Tool for Identifying Personal Data Recipients in Organisations Leveraging LLMs}

\author[a,b]{Oula Mardawi}
\author[a]{Hany F. Atlam}
\author[b]{Linda Abbas}

\affiliation[a]{organization={Cyber Security Centre, WMG, University of Warwick},
            city={Coventry},
            postcode={CV4 7AL},
            country={United Kingdom}}

\affiliation[b]{organization={Department of Computer Engineering, An-Najah National University},
            city={Nablus},
            postcode={P.O. Box 7},
            country={Palestine}} 

\begin{abstract}
The rapid proliferation of digital platforms and the increased complexity of data-sharing ecosystems have created significant challenges for maintaining data privacy and security. Websites and mobile applications often integrate third-party tracking mechanisms through libraries, software development kits (SDKs), or embedded JavaScript without users' explicit knowledge. These mechanisms collect personal data and transmit it to remote servers, contributing to the creation of comprehensive user profiles. Such practices raise considerable privacy concerns, as users lose control over their data, which can be exploited for monetisation or sold for secondary purposes without consent. This paper addresses these privacy risks by proposing the Receiver Organisations Identifier (ROI) tool to accurately identify third-party domain owners and data recipients. This paper presents a comprehensive theoretical comparison of cutting-edge literature and tools in the field of domain owner identification. It also proposes two novel tools, Proposed ROI-C (ChatGPT) and Proposed ROI-G (Gemini API), which leverage Large Language Models (LLMs) to analyse and extract owner-related texts from third-party domains. Through extensive validation using a dataset of 300 domains, the accuracy improved from 67\% with the original ROI to 90.72\% (Proposed ROI-C) and 84.00\% (Proposed ROI-G). Furthermore, Proposed ROI-C and ROI-G are the first domain owner identification tools to support non-English websites, achieving accuracy rates of 98\% (Proposed ROI-C) and 97\% (Proposed ROI-G). These findings demonstrate the value of integrating advanced LLMs into privacy analysis workflows, offering significant improvements in user privacy protection, trust-building globally and ensuring compliance with regulations like the General Data Protection Regulation (GDPR). 

\end{abstract}




\end{frontmatter}




\section{Introduction}
\label{introduction}

Over the past decade, the internet has experienced an unprecedented increase in the number of users, now reaching approximately 5.4 billion individuals in 2023, representing 67\% of the global population \citep{itu2024internet}. This growth has been paralleled by a significant expansion in the number of websites, now surpassing 1.1 billion \citep{nj2024websites}. Sharing personal information with a website during registration, profile updates, or while setting preferences may lead users to believe that their data is accessible only to the website. However, without their explicit knowledge, their information may be shared with third parties integrated into a website's backend, either as ‘libraries’ or ‘software development kits’ (SDKs) for mobile applications \citep{rodriguez2024sharing}, or through snippets of JavaScript code on websites. Typically, when a user interacts with an app or a website, third-party code gathers data from the session and links it to a unique identifier, which is then transmitted to a remote server controlled by the third party. As this code is often embedded across various apps or websites, the behaviour of a single user across multiple platforms can be aggregated into a comprehensive behavioural profile. This profile may include data such as the user's interests, demographics, viewed content, or geolocation. \citep{binns2020dissolving}

Third-party tracking serves several purposes: it can improve user experience by offering personalised content, facilitating payment processing, authentication, or security functions. However, it is also widely used for monetisation, targeted advertising or selling users' data for additional studies without their consent \citep{libert2015health}. Third-party trackers include Google Ads, DoubleClick, and Adobe Audience Manager, which go a step further by cross-referencing website visitors' data with external demographic and interest information and feeding it back to the first party. This practice raises significant privacy concerns. Users may lose control over their personal information, increasing the risk of data breaches or unauthorised access. Moreover, the absence of transparency and control in data management exposes organisations to significant financial risks. Companies that fail to adhere to major data protection regulations, such as General Data Protection Regulation (GDPR), face the potential of incurring substantial fines and penalties up to 4\% of annual revenue \citep{wolff2021gdpr}. These regulations impose stringent requirements on data collection, storage, and sharing practices, and non-compliance can result in severe legal and financial consequences.

Identifying the data controller (organisations that collect and manage personal data) is important for the data subjects (users), developers, privacy researchers and app marketplaces, especially with the increasing complexity of data-sharing ecosystems \citep{rodriguez2023roi}. Tools like WebXray, PolicyXray, and the Receiver Organisation Identifier (ROI) have been developed to help identify domain owners, but there is still room for improvement in performance and scope. This research aims to enhance the ROI tool using Large Language Models (LLMs) to propose new privacy policy analysis, thereby increasing the effectiveness of domain owner identification tools. This, in turn, aids in drafting accurate privacy policies and ensuring complete disclosure of all data controllers, thereby keeping the data subjects well-informed about the directions their data is taking across the internet. Such measures are crucial in safeguarding the company against fines related to non-compliance with international regulatory and compliance standards, such as the GDPR. Marketplaces can also utilise this tool to verify software compliance and ensure all necessary information is disclosed before allowing the publication of websites or applications on the internet. Identifying the owner of a domain is critical in mitigating risks associated with cybersecurity threats such as phishing and Distributed Denial of Service (DDoS) attacks.

The main contributions of this research are summarised as follows:

\begin{itemize}
    \item Introducing a novel LLM-enhanced framework for third-party domain ownership identification, improving the extraction and analysis of domain owner information from website privacy policies.    
    \item Proposing a robust methodology that leverages LLMs to semantically extract, interpret, and link domain ownership information from English-language privacy texts, overcoming the limitations of traditional rule-based and heuristic approaches.
    
    \item Conducting a comprehensive evaluation of the proposed model against state-of-the-art domain ownership identification methods, demonstrating significant improvements in accuracy and reliability.
    
    \item Evaluating two commercial LLMs (GPT-4o and Gemini-1.5-flash) as the analysis component of the tool.
    
    \item Validating the scalability and cross-lingual robustness of the proposed tool by testing its effectiveness on websites developed in the top five most widely used non-English languages.
    
    \item Demonstrating that integrating LLM-based extraction and analysis components into the ROI tool substantially enhances its ability to accurately identify personal data recipients, strengthening transparency and supporting regulatory compliance efforts.
\end{itemize}

The remainder of this paper is structured as follows. 
Section \textcolor{blue}{2} presents related works in the literature where state-of-the-art domain identifier tools are discussed and critically evaluated. 
Section \textcolor{blue}{3} introduces the proposed ROI model and discusses the techniques utilised in its design and implementation. 
Section \textcolor{blue}{4} presents the experimental results and discusses the evaluation of the proposed approach against state-of-the-art systems from the literature. 
Finally, Section \textcolor{blue}{5} provides a conclusion to the paper.

\begin{table}[h!]
\captionsetup{skip=0pt, justification=raggedright, singlelinecheck=false} 
\caption*{\textbf{Table 1}\\List of Abbreviations} 
\begin{tabular}{ll}
\toprule
\textbf{Abbreviation} & \textbf{Expanded abbreviation} \\
\midrule
ROI & Receiver Organisation Identifier \\
LLM & Large Language Model \\
NLP & Natural Language Processing \\
SDA & Supervisor Delegated Approval \\
CoT & Chain of Trust \\
RCoT & Recursive Chain of Trust \\
SLD & Second Level Domain \\
TLD & Top-Level Domain \\
DV & Domain Validation \\
CA & Certificate Authority \\
EV & Extended Validation \\
CT & Certificate Transparency \\
SSL & Secure Sockets Layer \\
TLS & Transport Layer Security \\
GDPR & General Data Protection Regulation \\
SVC & Support Vector Clustering \\
PIPL & Personal Information Protection Law \\
NIST & National Institute of Standards and Technology \\
ML & Machine Learning \\
SVM & Support Vector Machine \\
HTML & Hypertext Markup Language \\
SDKs & Software Development Kits \\
DDoS & Distributed Denial of Service \\
\bottomrule
\end{tabular}
\end{table}


\section{Related Work}
\label{sec:related}

\subsection{Domain Owner Identification Techniques}
\label{sec:sources}

Identifying the Organisation that receives personal data requires mapping a recipient domain to the Organisation that controls it. Prior work relies on three main sources: WHOIS registration data, SSL/TLS certificates, and privacy policies.

\textbf{WHOIS and RDAP.}
\label{sec:whois}
WHOIS provides domain registration information, including the registrar, registration dates, and registrant contact details. The Registration Data Access Protocol (RDAP) was introduced as its modern replacement, adding standardized responses, internationalization support, and secure access~\citep{icann2025}. WHOIS has been used to identify the owners of IP addresses and Autonomous System Numbers~\citep{gaber2024}, and, together with RDAP, to analyze over 23.5 million records of newly registered and potentially illicit domains~\citep{guo2026darkness}. However, its value for owner identification is declining. Following the introduction of the GDPR, over 85\% of large WHOIS providers redacted the records of registrants in the European Economic Area, and over 60\% also redacted those of registrants outside it~\citep{lu2022}. Registrants can also hide behind privacy or proxy services, and an analysis of 164 million WHOIS and RDAP records found inconsistencies in 7.6\% of domains, including registrar identifiers and creation dates~\citep{fernandez2024}. WHOIS data may therefore be incomplete, hidden, or inconsistent.

\textbf{SSL/TLS certificates.}
\label{sec:ssl}
Certificates bind a domain name to a public key and, depending on the validation level, may include the Organisation's name~\citep{keshvadi2023}. Extended Validation (EV) certificates offer the strongest identity assurance, yet about 70\% of issued certificates are Domain Validation (DV) certificates, which do not verify the Organisation~\citep{rodriguez2023roi}. Certificate authorities (CAs) have also issued certificates in error: Symantec issued 23 certificates without the knowledge of the domain owners, including Google~\citep{sleevi2015cert}. Gaps in the deployment of Certification Authority Authorization (CAA), Certificate Transparency, and DANE further weaken protection against improper issuance~\citep{tehrani2024}. Forged certificates have falsely claimed issuers such as Facebook and VeriSign~\citep{huang2014ssl}, and 109,570 certificates from recognized CAs were linked to 11,996 phishing domains~\citep{agarwal2025}. A valid certificate therefore does not reliably identify the Organisation behind a domain.

\textbf{Privacy policies.}
\label{sec:privacy}
A privacy policy is a public document describing how an Organisation collects, uses, and shares personal data~\citep{tang2021privacy}. Under Article~13 of the GDPR, data controllers must disclose their identity and contact details when collecting personal data~\citep{gdpr2016}, which makes privacy policies a direct source of ownership information. Their reliability is nevertheless limited. Policies are often incomplete, outdated, or inaccurate~\citep{xiang2023policychecker}; in a study of over 35,000 websites, only 73.0\% of Swiss-facing and 85.8\% of EU-facing privacy policies disclosed the controller's identity and contact details~\citep{nenadic2026swiss}. Their language is frequently vague and overly general~\citep{wagner2023privacy}, they tend to require a reading level above the population average~\citep{krumay2020readability}, and the lack of a standard format makes it hard to extract information consistently~\citep{morel2020sok}. Despite these limitations, privacy policies remain the most precise of the three sources~\citep{rodriguez2023roi_dataset}, which motivates automated techniques for analyzing them.

\subsection{Privacy Policy Analysis Techniques}
\label{sec:policy-analysis}

\textbf{Natural Language Processing (NLP).}
\label{sec:nlp}
Traditional NLP, using symbolic and statistical methods, has been applied to classify policy clauses by theme, such as data collection, consent, and third-party sharing. Statistical approaches based on supervised machine learning have been the most effective~\citep{delalamo2022privacy}. More recent work uses transformer models such as BERT to detect vague clauses about the categories of personal data processed~\citep{grundler2024}. A scoping review of 97 studies found machine learning and NLP among the main techniques for privacy policy analysis, but noted a lack of privacy-centric theoretical frameworks and user evaluations~\citep{vanderschyff2024}. These methods still struggle with nuanced, context-specific legal language~\citep{rodriguez2023roi}, and they depend on large manually annotated datasets that are costly to produce~\citep{klie2022annotation}.

\textbf{Large Language Models (LLMs).}
\label{sec:llms}
LLMs such as GPT-4 handle complex and implicit language better than traditional NLP, and perform well at clause classification and contextual interpretation~\citep{tornberg2023b}. GPT-3.5 has been shown to identify personal data types and answer questions about privacy practices accurately, although data retention remains challenging~\citep{salvi2024privacychat}. \citet{rodriguez2024llm_a} showed that a prompt-engineered GPT-4 Turbo configuration, using two-shot prompting and a temperature of zero, reaches F1-scores of 0.935 on MAPP and 0.930 on OPP-115. It outperformed Llama~2 and the symbolic tool PolicyLint, and performed comparably to supervised SVC classifiers (average F1 of 84.1\% vs.\ 86\%) without requiring annotated training data. For smaller open models, Low-Rank Adaptation (LoRA) fine-tuning matched or outperformed BERT-based baselines on four privacy policy corpora, whereas prompting alone performed poorly (micro-F1 of 0.694 vs.\ 0.916 on OPP-115)~\citep{chen2025llmpolicy}. LLMs nevertheless remain prone to hallucination~\citep{chen2025llmpolicy} and are not fully deterministic: even with a temperature of zero and a fixed seed, only 90.51\% of responses were consistent across runs~\citep{rodriguez2024llm_a}.

\textbf{Multilingual analysis.}
\label{sec:multilingual}
Automated privacy policy analysis has been developed and validated predominantly on English-language policies~\citep{moran2026multilingual}. \citet{moran2026multilingual} applied the method of \citet{rodriguez2024llm_a} to OPP-115 and MAPP machine-translated into all 24 official EU languages, obtaining stable macro-F1 scores between 0.908 and 0.939. In a subsequent audit of Spanish Android apps, they found that public-sector apps almost exclusively publish Spanish-language policies, which English-only analysis would leave unexamined. \citet{nenadic2026swiss} built an expert-annotated benchmark of 120 policies in German, French, Italian, and English, and used GPT-5 to detect GDPR disclosures without translation. Disclosure of the controller's identity was among the less stable results, with F1-scores of 0.93 in English, 0.91 in German, 0.95 in Italian, but 0.83 in French.

\subsection{Tools for Domain Owner Identification}
\label{sec:tools}

While research on registration data, certificates, and privacy policies is extensive, few tools automate domain owner identification.

\textbf{WebXray and PolicyXray.}
\label{sec:webxray}
WebXray was one of the first tools to identify the organisations behind third-party domains, using WHOIS lookups~\citep{libert2015health}. It remains widely used: \citet{mccoy2024} found that 96\% of hospital websites sent user data to third parties, while only 56.3\% of their privacy policies named the receiving companies, and \citet{atasoy2025} found pixel tracking in 66\% of hospital-year observations across 1,201 US hospitals. PolicyXray extends WebXray by extracting privacy policies and checking whether they disclose the third parties that WebXray detects~\citep{libert2018audit}. Because it relies on keyword matching, it is sensitive to variations in policy structure and wording, and can produce false positives and false negatives.

\textbf{ROI.}
\label{sec:roi}
\citet{rodriguez2023roi_dataset} compared the three sources on 100 domains known to receive personal data. Privacy policy analysis was the most precise (93.34\%), followed by WHOIS (87.18--94.87\%, but with many records hidden or incomplete) and SSL certificates (66.67\%, with the organisation correctly identified in only 20\% of cases). Building on these results, their Receiver Organisation Identifier (ROI) first analyzes the English-language privacy policy using an SVM classifier and named entity recognition to find the data controller, and falls back to WHOIS when no policy is found~\citep{rodriguez2023roi}. ROI achieved an accuracy of 67\%~\citep{rodriguez2023roi_dataset}.

An earlier version of ROI was applied to 1,000 Android apps~\citep{rodriguez2022}, and in a later compliance assessment of personal data transfers in Android apps, ROI reached a precision of 95.71\%, slightly below that of  ChatGPT API on the same task~\citep{rodriguez2024sharing}.

\textbf{WhoseDomain.}
\citet{sebastian2023whosedomain} combine WHOIS records, passive DNS, TLS certificates, and website content, including privacy policies, terms of service, and copyright notices. NLP and a ranking step separate the true owner from other organisations mentioned on the site. On 739 domains, WhoseDomain achieved an F1-score of 0.94, compared with 0.59 using WHOIS alone, and attributed 84\% of previously unattributed tracking domains.

\subsection{Research Gap}
\label{sec:gap}

Prior work shows that privacy policies are the most precise source for identifying the organisation  behind a domain~\citep{rodriguez2023roi_dataset}, and that LLMs can analyze these policies accurately, including across languages~\citep{rodriguez2024llm_a, moran2026multilingual, nenadic2026swiss}. \citet{rodriguez2024llm_a} identify integrating LLM-based analysis into automated privacy compliance systems as future work. However, three limitations remain. First, ROI processes only English-language privacy policies~\citep{rodriguez2023roi}, even though many organisations, particularly public-sector ones, publish their policies only in local languages~\citep{moran2026multilingual}. Second, multilingual LLM studies detect which data practices a policy discloses~\citep{moran2026multilingual}, or whether a controller is named at all~\citep{nenadic2026swiss}, but do not extract the controller's name and link it to the recipient domain; \citet{nenadic2026swiss} even replaced organisation names with placeholders before analysis. Third, controller information is among the hardest disclosures for LLMs to detect, and accuracy varies by language~\citep{nenadic2026swiss}. 
This paper addresses these gaps by introducing Proposed ROI, which integrates LLMs into the ROI tool to extract the name of the organisation that owns a recipient domain. Unlike prior multilingual studies, Proposed ROI does not only detect whether a controller is disclosed, but returns the controller's name and links it to the domain. To reduce its dependence on privacy policies alone, it also analyzes the ``About Us'' and ``Contact Us'' pages and the website footer, and it handles non-English websites without a separate translation step.

\section{Proposed Approach: Proposed ROI}
\label{sec:approach}

Existing domain owner identification tools depend heavily on WHOIS records, which are increasingly redacted or inconsistent, and on supervised NLP models that must be retrained as privacy policies change~\citep{rodriguez2023roi}. Tools that harvest privacy policies at scale can also trigger rate limiting or IP blocking, which leaves some websites unanalysed~\citep{libert2018audit}. To address these limitations, we propose Proposed ROI, which replaces the NLP-based analysis component of ROI with Large Language Models (LLMs). We implement two versions: Proposed ROI-C, which uses the ChatGPT API, and Proposed ROI-G, which uses the Gemini API.

\begin{figure}[!htp]
  \centering
  \includegraphics[width=\columnwidth]{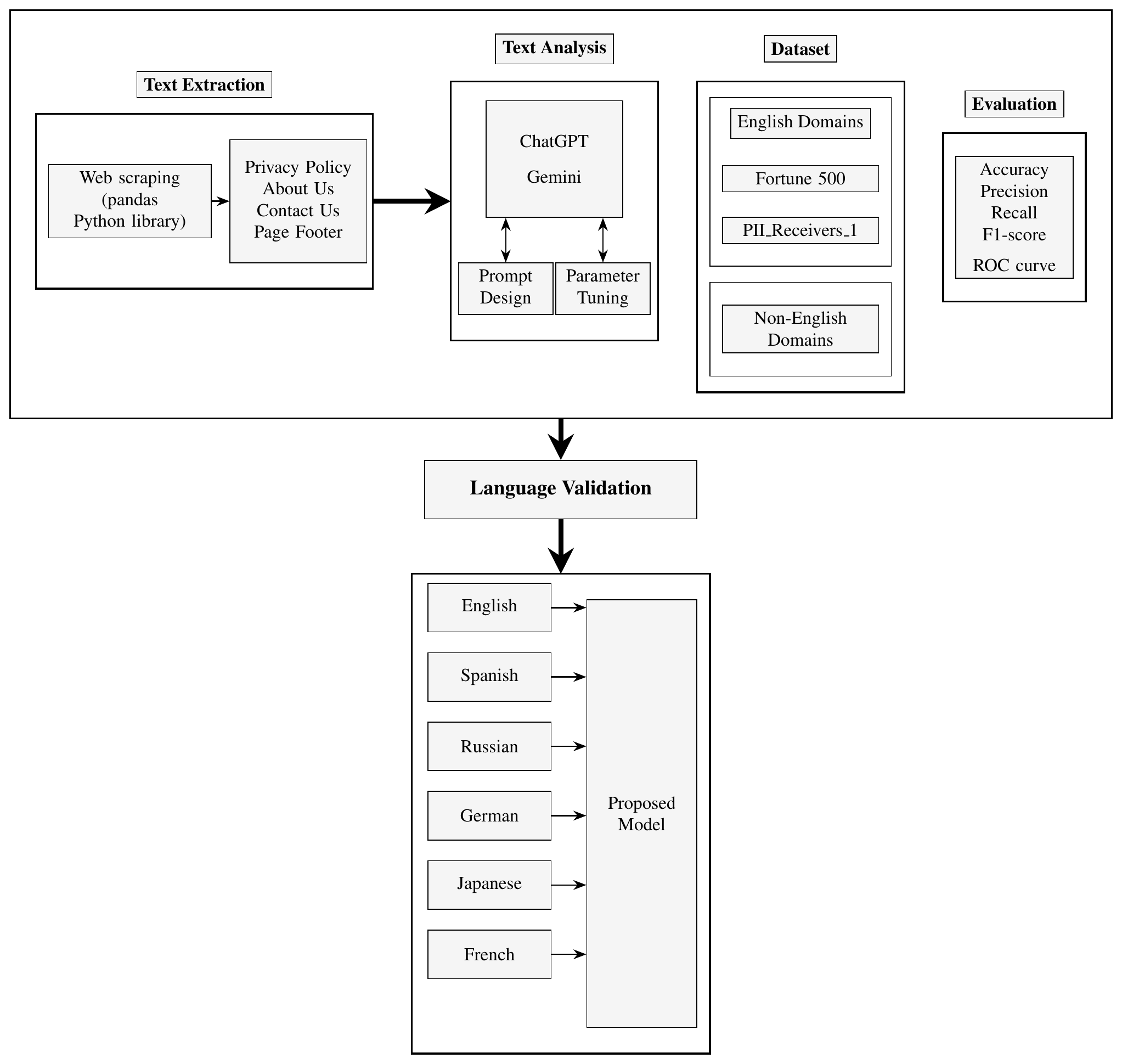}
  \caption{The structure of the proposed Proposed ROI tool.}
  \label{fig:proposed-work}
\end{figure}

The Proposed ROI works in two main stages, as shown in Fig.~\ref{fig:proposed-work}. First, a website text extractor collects owner-related text from each domain (Section~\ref{sec:extractor}). Second, an LLM-based analyser identifies the domain owner from the extracted text (Section~\ref{sec:analyser}). The same prompts also handle websites written in languages other than English (Section~\ref{sec:multilingual-identifier}).

\subsection{Website Text Extractor}
\label{sec:extractor}

Previous tools rely mainly on privacy policies, which are often long, difficult to interpret, and do not always name the organisation behind the website. Our extractor therefore collects text from several parts of a website that commonly identify its owner: the privacy policy, the ``About Us'' and ``Contact Us'' pages, and the website footer. The extractor is implemented in Python using the \texttt{requests} and \texttt{BeautifulSoup} libraries.

\begin{figure}[htp!]
  \centering
  \includegraphics[width=\columnwidth]{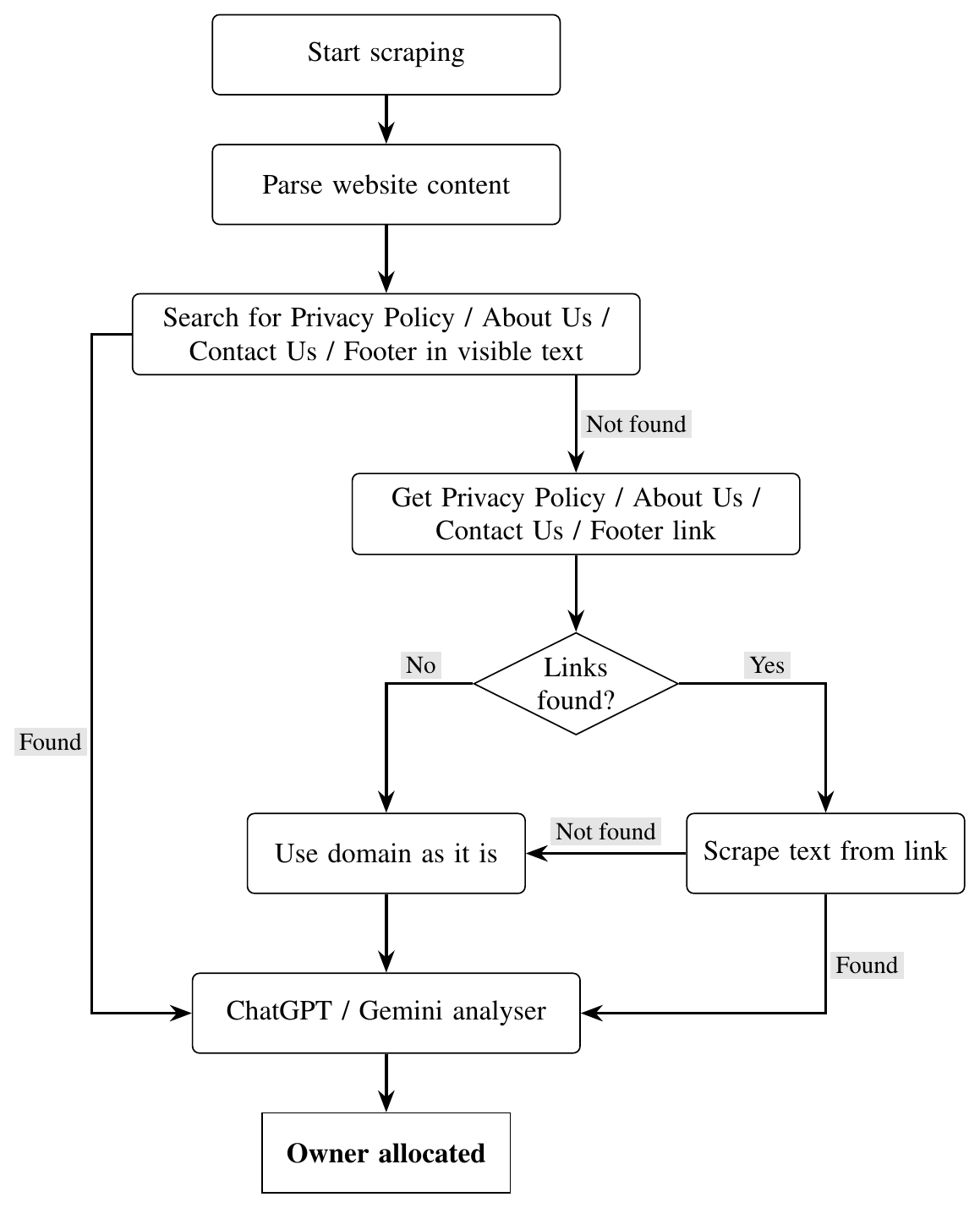}
  \caption{Flowchart of the website text extractor.}
  \label{fig:extractor}
\end{figure}

For each domain, the extractor first parses the home page and collects visible text blocks that mention privacy or policy. It then looks for a link to the privacy policy and, if one is found, retrieves the full policy text. Because websites name these pages in different ways, links are matched using several keywords, such as ``privacy policy'', ``privacy'', ``terms of service'', and ``terms and conditions''. The same steps are repeated for the ``About Us'' page (using keywords such as ``about us'', ``our story'', and ``who we are'') and the ``Contact Us'' page (using keywords such as ``contact us'', ``get in touch'', and ``support''). Relative links are converted into absolute URLs before they are requested. Finally, the extractor collects the text of the page footer, which often contains a copyright notice with the owner's name. Each collected text is passed separately to the LLM-based analyser. Fig.~\ref{fig:extractor} summarises this process.

If the website cannot be reached, the extractor retries with the main domain (for example, \texttt{example.com} instead of a subdomain). If the retry also fails, or the server returns an error status such as HTTP 404, the tool falls back to identifying the owner from the URL alone (Section~\ref{sec:analyser}). Each request uses a 10-second timeout.

\subsection{LLM-Based Text Analyser and Owner Identifier}
\label{sec:analyser}

The analyser replaces the SVM classifier and named entity recognition used in ROI with an LLM that reads the extracted text and returns the name of the domain owner. Its design follows the  ChatGPT API framework for privacy policy analysis proposed by \citet{rodriguez2024llm_a}, which was developed using the Design Science Research methodology~\citep{brocke2020design}. Both versions of the tool share the same extraction pipeline and prompts, and differ only in the LLM and its parameter settings (Section~\ref{sec:parameters}).

The analyser provides two functions. The first extracts the owner from each collected website text. The second extracts the owner from the URL alone. It is used when no website text can be collected, and it is also applied to every domain as an additional source of evidence. For the URL function, the model is instructed to give the full name if the owner is abbreviated, to identify the top-level owner for platforms, and to report any larger organisation associated with the owner. If the API call fails, for example because the text exceeds the model's input limit, only the first half of the text is resent, and this is repeated until the call succeeds.

As a result, each domain may receive several candidate owner names, from the privacy policy, the ``About Us'' and ``Contact Us'' pages, the footer, and the URL. All candidate owner names returned for a domain, together with the model's stated confidence level, were recorded and compared manually with the ground-truth owner identified during annotation (Section~\ref{sec:metrics}).

\subsubsection{Prompt Design}
\label{sec:prompt}

\begin{figure}[htp!]
  \centering
  \includegraphics[width=\columnwidth]{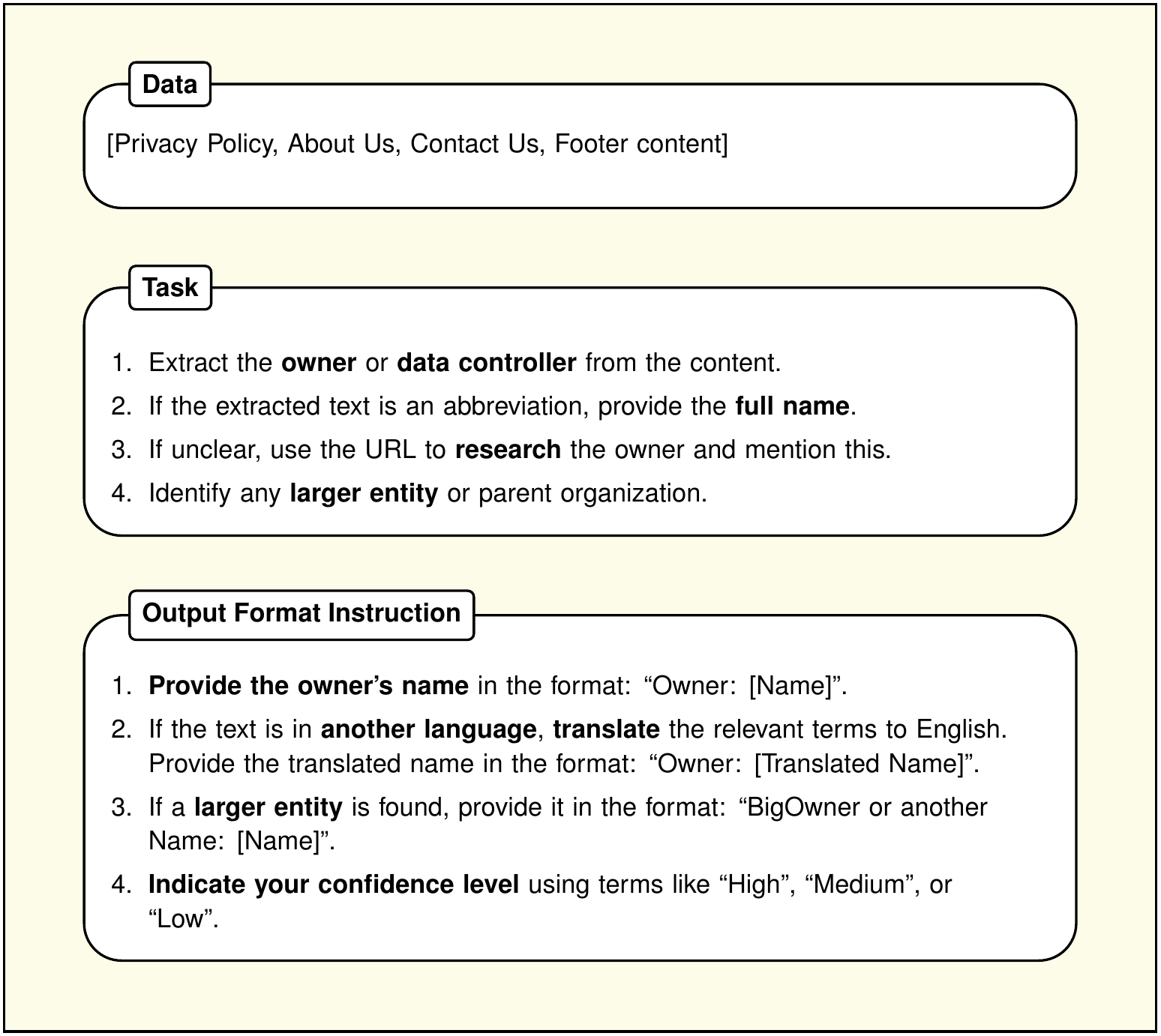}
  \caption{Baseline prompt design.}
  \label{fig:prompt-baseline}
\end{figure}

\begin{figure}[htp!]
  \centering
  \includegraphics[width=\columnwidth]{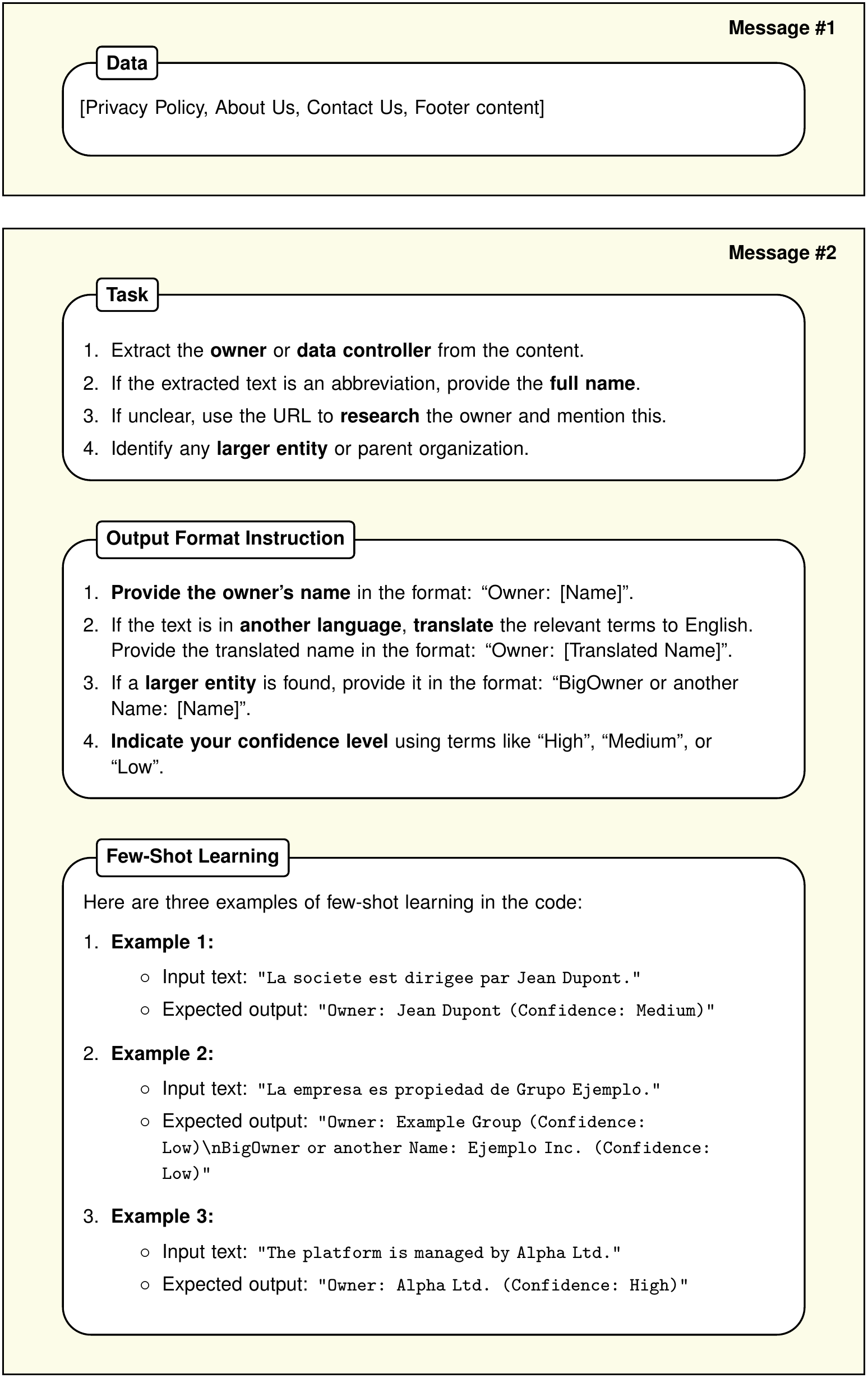}
  \caption{Final prompt design for owner extraction from text.}
  \label{fig:prompt-final}
\end{figure}

The prompts were refined iteratively, following the prompt engineering strategies identified by \citet{rodriguez2024llm_a}. The baseline prompt uses a Data--Task--Output structure (Fig.~\ref{fig:prompt-baseline}): the \emph{Data} part contains the extracted text, the \emph{Task} part asks the model to identify the owner or data controller, and the \emph{Output} part specifies the format of the answer. The final prompt for owner extraction from text (Fig.~\ref{fig:prompt-final}) improves on this baseline in four ways:
\begin{itemize}
  \item \textbf{Role definition:} the prompt opens by describing the model as an expert in identifying ownership information.
  \item \textbf{Data placement:} the extracted text is placed at the start of the prompt and repeated at the end, immediately before the request for an answer.
  \item \textbf{Detailed instructions:} the task specifies how to handle abbreviations, parent organisations, unclear cases, and non-English text, and asks the model to state its confidence as ``High'', ``Medium'', or ``Low''.
  \item \textbf{Few-shot prompting:} three examples (three-shot) show the expected answer format, including two non-English cases.
\end{itemize}
The prompt for owner extraction from URLs uses the same role definition, instructions, and output format, without few-shot examples.

\subsubsection{Parameter Configuration}
\label{sec:parameters}

Table~\ref{tab:parameters} lists the models and parameters used. In Proposed ROI-C, GPT-4o was used for owner extraction from URLs, which needs only short outputs, and GPT-4o-mini was used for owner extraction from text, as it supports longer outputs at a lower cost. Both models were run with a temperature of 0, following the recommendation of \citet{rodriguez2024llm_a} for consistent outputs when analysing legal text, and with the API's default top-$p$ of 1. A \emph{system} message defined the model's role, and a \emph{user} message contained the prompt. In Proposed ROI-G, Gemini-1.5-flash was used for both tasks with the default generation settings provided by Google AI Studio at the time of the experiments: a temperature of 1, top-$p$ of 0.95, and top-$k$ of 64. The two versions therefore differ in sampling settings as well as in the underlying model; we discuss the effect of this difference in Section~\ref{sec:limitations}.

\begin{table}[t]
\centering
\caption{Models and parameters used in Proposed ROI}
\label{tab:parameters}
\footnotesize
\renewcommand{\arraystretch}{1.2}
\begin{tabular}{|p{0.22\columnwidth}|p{0.2\columnwidth}|p{0.2\columnwidth}|p{0.2\columnwidth}|}
\hline
\textbf{Parameter} & \textbf{GPT-4o} & \textbf{GPT-4o-mini} & \textbf{Gemini-1.5-flash} \\ \hline
Version & ROI-C & ROI-C & ROI-G \\ \hline
Task & Owner from URL & Owner from text & Both \\ \hline
Max.\ output tokens & 100 & 150 & 8,192 \\ \hline
Temperature & 0 & 0 & 1 \\ \hline
Top-$p$ & 1 (default) & 1 (default) & 0.95 \\ \hline
Top-$k$ & -- & -- & 64 \\ \hline
\end{tabular}
\end{table}

\subsection{Multilingual Domain Owner Identifier}
\label{sec:multilingual-identifier}

ROI and earlier tools such as WebXray and PolicyXray analyse only English-language text. Proposed ROI instead relies on the LLM's ability to read text in many languages. The prompt for owner extraction from text instructs the model: ``If the text is in a different language, translate the relevant terms to English if possible. Provide the translated name in the format: `Owner: [Translated Name]'.'' Two of the three few-shot examples are in French and Spanish. As a result, the same pipeline handles websites in any language supported by the LLM, without a separate translation step or language-specific NLP models.

\section{Evaluation}
 \label{sec:evaluation}

 \subsection{Experimental Setup}
 \label{sec:setup}


This section describes the datasets used to evaluate Proposed ROI, the implementation environment, the evaluation metrics, and the ethical considerations of the study.

\subsection{Datasets}
\label{sec:datasets}

The data collection process for this research involved several stages, designed to evaluate the effectiveness of the enhanced ROI tool in identifying domain owners through privacy policy analysis. The primary focus was on gathering relevant domain and privacy policy data from both English and non-English websites to facilitate the testing and comparison of the ROI tool, the original WebXray tool, and various LLMs such as  ChatGPT API and Gemini API. To evaluate the proposed enhanced ROI tool, two datasets which were used to test ROI and WebXray were selected \citep{rodriguez2023roi_dataset}:

\begin{itemize}
\item \textbf{Fortune 500 Dataset:} This dataset contains 100 domains of well-established and widely recognised companies. These domains were chosen as they represent prominent entities with well-structured websites, making them ideal for testing the accuracy and robustness of the enhanced ROI tool's privacy policy extraction capabilities.
\item \textbf{PII\_Receivers\_1 Dataset:} This dataset consists of randomly collected domains, providing a broader sample that includes less prominent websites. The variety of domains in this dataset allows for a more comprehensive test of the tool's performance across different types of websites.

\end{itemize} 
Both datasets were tested using the enhanced ROI tool, and the results were compared with those of the ROI tool and WebXray. Performance metrics such as precision, recall, accuracy, and F1-score were calculated to validate the improvements introduced by the LLM-enhanced tool.

To address the limitations of previous tools, which were primarily focused on English-language websites, a key aspect of the data collection process was gathering non-English domains following Libert’s data collection methodology \citep{libert2015health}. The top five most used non-English languages on the internet were selected: Spanish, German, Russian, Japanese, and French. The domains were collected in a dataset called 5\_Languages.

\begin{figure}[H]
  \centering
  \includegraphics[width=\columnwidth]{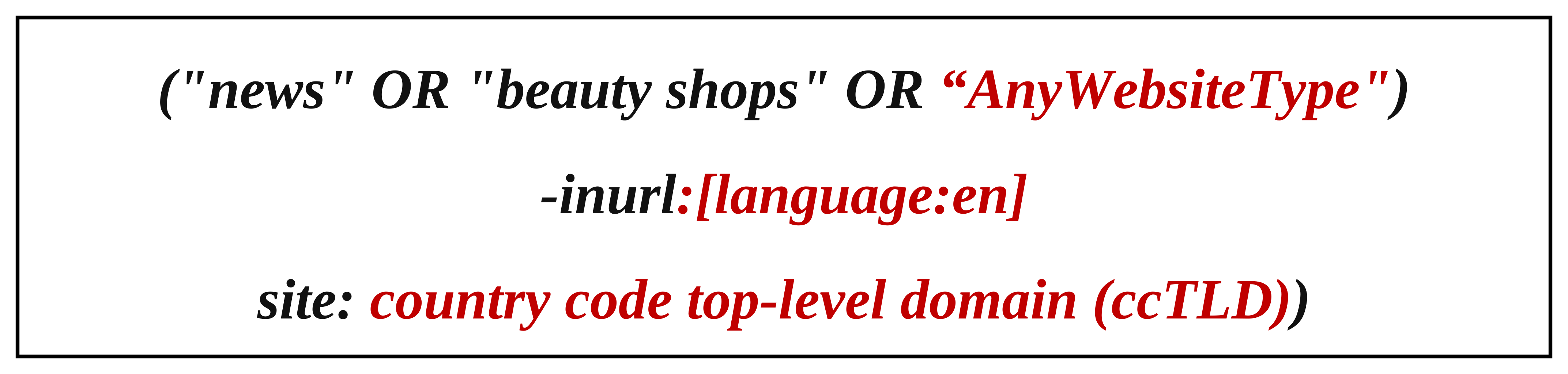}
  \caption{Search Query Template for Collecting Non-English Domains}
  \label{fig:search_query}
\end{figure}

For each language, a sample of 20 domains was collected using Boolean search queries on the Google Chrome search engine as shown in figure \ref{fig:search_query}.

Websites from various industries, including restaurants, hotels, banks, and beauty salons, were selected to ensure sector diversity. English-language websites were excluded. A total of 100 non-English domains (the top 20 for each language) were collected and processed using the enhanced ROI tool to assess its performance in multilingual contexts. Privacy policies were scraped using Python libraries such as requests and BeautifulSoup. The collected data was cleaned and standardised using tldextract and urllib.parse. 

In addition to privacy policies, the ``About Us'' and ``Contact Us'' pages, the website footer, and the URL were analysed for every domain (Section~\ref{sec:extractor}). Websites served over insecure HTTP were excluded, and only HTTPS websites were included to ensure secure connections and reliable data extraction. Potentially unreliable domains were also removed from the dataset.

To prevent potential Denial of Service (DoS) attacks, the number of website requests was minimised. When restrictions were encountered, scraping was stopped, and alternative methods, such as analysing the second-level domain (SLD) and using the LLMs' internal knowledge, were applied.

\subsection{Implementation Environment}
\label{sec:environment}
To address the limitations of previous tools, this research adopts a quantitative experimental design to develop and evaluate an enhanced version of the ROI tool. The experiment involves the integration of advanced LLMs to replace traditional NLP techniques for extracting domain ownership information from privacy policies. Various approaches, including prompt engineering, RCoT, CoT reasoning, two-shot fine-tuning and optimising LLM parameters such as temperature and seed settings, following the Design Science Research (DSR) methodology \citep{brocke2020design} that is used to propose a  ChatGPT API framework for privacy policy analysis by \citep{rodriguez2023roi}, were identified as optimal for achieving high accuracy in privacy policy analysis.\\
The objective is to develop a more accurate and efficient system for identifying domain owners by utilising various LLMs and comparing their capabilities across multiple languages, while reducing time and effort. Experimentation is the primary methodology for testing and validating the effectiveness of the proposed tool. The Proposed ROI tool was evaluated using the same dataset employed in David’s work \citep{rodriguez2023roi} to test ROI and WebXray. This ensured consistency in testing and validation, allowing for a direct comparison between the tools. Additionally, cross-validation was conducted through checking the tool’s results against manual annotation, where the correct domain owners were identified and verified, ensuring the reliability of the experimental results. The second objective of the experiment was to analyse the performance differences between  ChatGPT API and Gemini API in extracting domain owners for analysis. To achieve this, the same testing experiment was conducted twice—once using ChatGPT's API and once using Gemini's API. This comparative analysis aimed to highlight any discrepancies in the performance of the two LLMs when identifying domain owners, providing valuable insights into the capabilities of each model in handling text extraction tasks. The last significant objective was to evaluate the proposed tool’s effectiveness across multiple languages. Proposed ROI was tested on a dataset of 100 domains representing different languages. The results were then cross-validated through manual annotation to ensure the accuracy of domain owner identification for non-English websites.\\
This aspect of the experimentation aimed to assess the tool’s multilingual capabilities, filling a critical gap in existing methodologies. In the final stage of the experiment, the performance of the proposed ROI tool was compared with that of ROI and WebXray using four key metrics: precision, recall, F1-score, and accuracy. These metrics were calculated for the proposed ROI tool and compared with the corresponding values for the original ROI and WebXray. Additionally, the calculations were performed using both the ChatGPT API and Gemini APIs to determine which LLM model was more effective in identifying domain owners. A further analysis was conducted to test the four metrics on non-English domains, with the performance metrics for each language calculated separately. This provided insight into how well each LLM interpreted and processed different languages, enabling a more nuanced understanding of the strengths and weaknesses of each model in multilingual contexts.

\begin{table}[H]
\centering
\caption{Hardware and Software Configuration of the Experimental Environment}
\label{tab:experiment_specifications}
\footnotesize
\renewcommand{\arraystretch}{1.2}
\begin{tabular}{|p{0.45\columnwidth}|p{0.45\columnwidth}|}
\hline
\textbf{Specification} & \textbf{Description} \\ \hline
Operating System (OS) & Windows 11 Enterprise \\ \hline
Processor & Intel Core i7-8550U CPU @ 1.80 GHz (1.99 GHz) \\ \hline
Installed RAM & 16.0 GB \\ \hline
System Type & 64-bit operating system, x64-based processor \\ \hline
Integrated Development Environment (IDE) & Visual Studio 2022 \\ \hline
Programming Language & Python 3.12.3 \\ \hline
Version Control and Code Management & GitHub (Git) \\ \hline
\end{tabular}
\end{table}

The experimental process leveraged several software libraries, each chosen to optimise the efficiency and accuracy of the web scraping and data analysis. Below is a detailed breakdown of the libraries utilised in the project:
\begin{itemize}
\item \textbf{pandas:} A powerful Python library used for data manipulation and analysis. In this research, it was employed to import domain data from an Excel file into the Python environment. The data was then transformed into a list of lists, which facilitated easier manipulation during the scraping process.

\item\textbf{requests:} this library is essential for making HTTPS requests, allowing the retrieval of web page content. In this research, it was used to fetch the content of web pages by sending GET requests to the specified URLs. This step was crucial for obtaining the HTML content needed for the web scraping process.

\item \textbf{BeautifulSoup:} it is a library used to parse HTML and XML documents. In this study, it was employed to parse HTML content, enabling the extraction of specific data elements such as links and text that are relevant for identifying domain ownership.

\item \textbf{tldextract:} this library was used to decompose domain names into their core components (e.g., subdomain, domain, and suffix). In the research, the extract\_main\_domain function utilised tldextract to standardise URLs, ensuring clean and formatted web addresses for further analysis and processing.

\item \textbf{urllib.parse (urljoin):} It was used to construct full URLs from relative links. In the experiment, urljoin ensured that relative links were correctly converted into absolute URLs, which is critical for the web scraper to access the correct web pages during data extraction.

\item \textbf{Google Generative AI Library (genai):} this library provides access to Google's generative AI models for advanced text analysis and generation. In the experiment, genai was configured to process textual data extracted from websites, including "About Us", "Contact Us", and privacy policy pages. It enhanced domain ownership identification through AI-driven insights.


\item \textbf{OpenAI Library (openai):} This library was employed to access sophisticated NLP models like GPT-4o and GPT-4o mini. In this research, the ChatGPT API was used to interpret complex legal and technical documents, such as privacy policies and terms of service, to extract subtle information that contributes to more accurate identification of domain ownership.
\end{itemize}

This experimental setup, utilising both hardware and an array of software libraries, was designed to ensure an efficient, accurate, and scalable approach to identifying domain ownership across a range of web pages.


\subsection{Evaluation Metrics}
\label{sec:metrics}

\noindent
\textbf{1- Precision:}
This metric measures the accuracy of positive predictions. In simpler terms, it answers the question: "Out of all the domains identified as belonging to a particular owner, how many were correctly identified?" Precision is particularly important when the cost of a false positive is high.

\begin{equation}
{Precision} = \frac{TP}{TP + FP}
\end{equation}

\noindent
\textbf{2- Recall:}
(also known as Sensitivity or True Positive Rate): This metric measures the ability of a model to find all the relevant owners within selected domains. This metric answers, "Of all the actual domains owned by a specific entity, how many did the tool identify?" High recall is crucial when it’s essential not to miss any positive instances.

\begin{equation}
{Recall} = \frac{TP}{TP + FN}
\end{equation}

\noindent
\textbf{3- Accuracy:}
It gives a straightforward measure of how often the tool is correct in identifying ownership across all domains tested. Accuracy is useful when you want a quick measure of performance, especially for balanced datasets.

\begin{equation}
Accuracy = \frac{TP + TN}{TP + TN + FP + FN}
\end{equation}

\noindent
\textbf{4- F1-Score:}
This metric is the harmonic mean of precision and recall and thus considers both false positives and false negatives.

\begin{equation}
\mathit{F1\mbox{-}Score} =
\frac{2 \times \mathit{Precision} \times \mathit{Recall}}
{\mathit{Precision} + \mathit{Recall}}
\end{equation}

To compare the effectiveness of the WebXray, ROI, Proposed ROI-C, and Proposed ROI-G models in identifying recipients of personal data, the Receiver Operating Characteristic (ROC) curve is used as a fundamental tool for evaluating the performance of binary classifiers. It visualises the trade-off between the True Positive Rate (TPR) and False Positive Rate (FPR) across various threshold settings. TPR, also known as recall, measures the proportion of actual positives that are correctly identified, while FPR indicates the proportion of negatives that are incorrectly classified as positives. The ROC curve plots TPR against FPR, providing a comprehensive view of the model's ability to discriminate between classes. The following equation shows the calculation of FPR and TPR.

\begin{equation}
\mathit{TPR} =
\frac{\mathit{True\ Positives\ (TP)}}
{\mathit{True\ Positives\ (TP)} + \mathit{False\ Negatives\ (FN)}}
\end{equation}

\vspace{0.3cm}

\begin{equation}
\mathit{FPR} =
\frac{\mathit{False\ Positives\ (FP)}}
{\mathit{False\ Positives\ (FP)} + \mathit{True\ Negatives\ (TN)}}
\end{equation}


\section{Results}
\label{sec:results}

\subsection{English Domain Owner Identification}
\label{sec:results-english}

The proposed website's Text Analyser module, integrated with an error handler, enhances the tool by ensuring accurate and reliable results. It broadens the scope of texts that may contain owner information and be useful for extraction. Furthermore, the Effective LLM for Text Analysis and Owner Extractor is the core module that analyses the websites' extracted texts and extracts the owner based on crafted instructions. Cross-validation was performed between the tools' outputs and manual annotations to identify the True Positives (TP), False Positives (FP), False Negatives (FN), and True Negatives (TN) for the current tools, as well as the proposed ROI tool in two versions: one using the ChatGPT API (C) and the other using Gemini API (G) for the two datasets. Notably, True Negatives are zero since every domain must have an identified owner.

Based on the values in Table~\ref{tab:dataset_values}, by applying the values to the performance metrics equation, the metrics are calculated for both datasets as shown below in Tables ~\ref{tab:pii_metrics} and ~\ref{tab:fortune_metrics} to find changes in accuracy and provide a comparison between ChatGPT API and Gemini API in text analysis and extraction tasks.

\begin{table}[H]
\centering
\caption{Dataset Values for PII\_Receivers\_1 and Fortune500}
\label{tab:dataset_values}
\footnotesize
\renewcommand{\arraystretch}{1.3}
\begin{tabular*}{\columnwidth}{@{\extracolsep{\fill}}|l|c|c|c|c|c|c|c|c|@{}}
\hline
 & \multicolumn{4}{c|}{\textbf{PII\_Receivers\_1}} & \multicolumn{4}{c|}{\textbf{Fortune500}} \\ \cline{2-9}
\textbf{Tool} & \textbf{TP} & \textbf{FP} & \textbf{FN} & \textbf{TN} & \textbf{TP} & \textbf{FP} & \textbf{FN} & \textbf{TN} \\ \hline
WebXray & 21 & 0 & 79 & 0 & 8 & 0 & 92 & 0 \\ \hline
ROI & 67 & 3 & 30 & 0 & 95 & 0 & 5 & 0 \\ \hline
Proposed ROI-C & 89 & 8 & 1 & 0 & 100 & 0 & 0 & 0 \\ \hline
Proposed ROI-G & 84 & 15 & 1 & 0 & 100 & 0 & 0 & 0 \\ \hline
\end{tabular*}
\end{table}

\begin{table}[H]
\centering
\caption{PII\_Receivers\_1 Dataset Performance Metrics}
\label{tab:pii_metrics}
\footnotesize
\renewcommand{\arraystretch}{1.2}
\begin{tabular*}{\columnwidth}{@{\extracolsep{\fill}}|l|c|c|c|c|@{}}
\hline
\textbf{Tool} & \textbf{Precision} & \textbf{Recall} & \textbf{Accuracy} & \textbf{F1-Score} \\ \hline
WebXray & 100.00\% & 21.00\% & 21.00\% & 34.71\% \\ \hline
ROI & 95.71\% & 69.07\% & 67.00\% & 80.24\% \\ \hline
Proposed ROI-C & 91.67\% & 98.88\% & 90.72\% & 95.14\% \\ \hline
Proposed ROI-G & 84.85\% & 98.82\% & 84.00\% & 91.30\% \\ \hline
\end{tabular*}
\end{table}

\begin{table}[H]
\centering
\caption{Fortune500 Dataset Performance Metrics}
\label{tab:fortune_metrics}
\footnotesize
\renewcommand{\arraystretch}{1.2}
\begin{tabular*}{\columnwidth}{@{\extracolsep{\fill}}|l|c|c|c|c|@{}}
\hline
\textbf{Tool} & \textbf{Precision} & \textbf{Recall} & \textbf{Accuracy} & \textbf{F1-Score} \\ \hline
WebXray & 100.00\% & 8.00\% & 8.00\% & 14.81\% \\ \hline
ROI & 100.00\% & 95.00\% & 95.00\% & 97.44\% \\ \hline
Proposed ROI-C & 100.00\% & 100.00\% & 100.00\% & 100.00\% \\ \hline
Proposed ROI-G & 100.00\% & 100.00\% & 100.00\% & 100.00\% \\ \hline
\end{tabular*}
\end{table}

The results demonstrate significant improvements in overall performance, particularly in recall and accuracy, highlighting the importance of the proposed methods. \textbf{Precision} indicates the percentage of identified owners that are correct. WebXray exhibits perfect precision (100.00\%), meaning it produced no false positives. However, this came at the cost of recall, with the model only identifying 21.00\% of relevant domains. While ROI maintained high precision (95.71\%), its recall (69.07\%) still indicated a loss in identifying owners. In contrast, Proposed ROI-C and Proposed ROI-G maintained strong precision at 91.67\% and 84.85\%, respectively, while significantly improving recall. This demonstrates that the new tools not only make accurate predictions but also capture a far larger proportion of true positives.

Regarding \textbf{Recall}, or the ability to capture all domains' owners, the new models show the most significant improvement. WebXray struggled in this metric with a recall of only 21.00\%, severely limiting its practical use in scenarios that require comprehensive detection. ROI performed better with a recall of 69.07\%, but both Proposed ROI-C (98.88\%) and Proposed ROI-G (98.82\%) greatly surpassed the earlier tools. These near-perfect recall values indicate that the new tools can reliably capture almost all positive instances, making them highly effective for applications requiring thorough analysis, such as privacy policy compliance and domain analysis.

\textbf{Accuracy}, which reflects the performance of the tools, illustrates the improvements. WebXray had a low accuracy of 21.00\%, reflecting its limited ability to correctly handle the dataset. ROI improved accuracy to 67.00\%, but both Proposed ROI-C (90.72\%) and Proposed ROI-G (84.00\%) showed significant enhancements. These results indicate that the new models are far more capable of consistently making correct predictions across various data points.

The \textbf{F1-Score}, which provides a clear indicator of overall model performance, highlights the added value of the proposed tool. WebXray had an F1-Score of 34.71\%, demonstrating an imbalance between its high precision and low recall. ROI improved on this with an F1-Score of 80.24\%, reflecting a more balanced performance. However, the F1-Scores of Proposed ROI-C (95.14\%) and Proposed ROI-G (91.30\%) showcase their superior ability to maintain a strong balance between identifying domains' owners (high recall) and minimising false positives (high precision).

\begin{figure}[H]
\centering
\includegraphics[width=0.9\columnwidth]{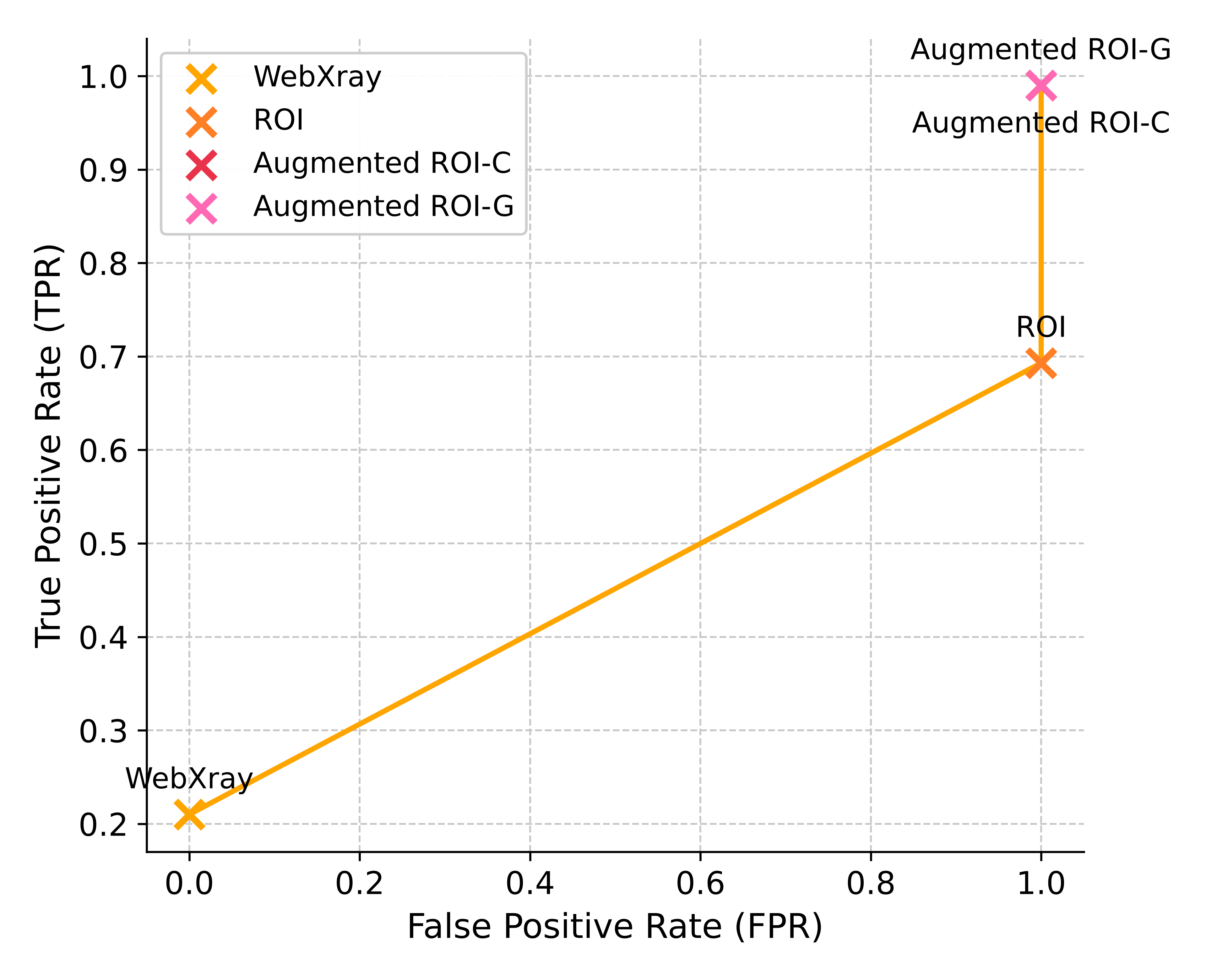}
\caption{ROC Curve for PII\_Receivers\_1 Dataset}
\label{fig:roc_pii}
\end{figure}

\begin{figure}[H]
\centering
\includegraphics[width=0.9\columnwidth]{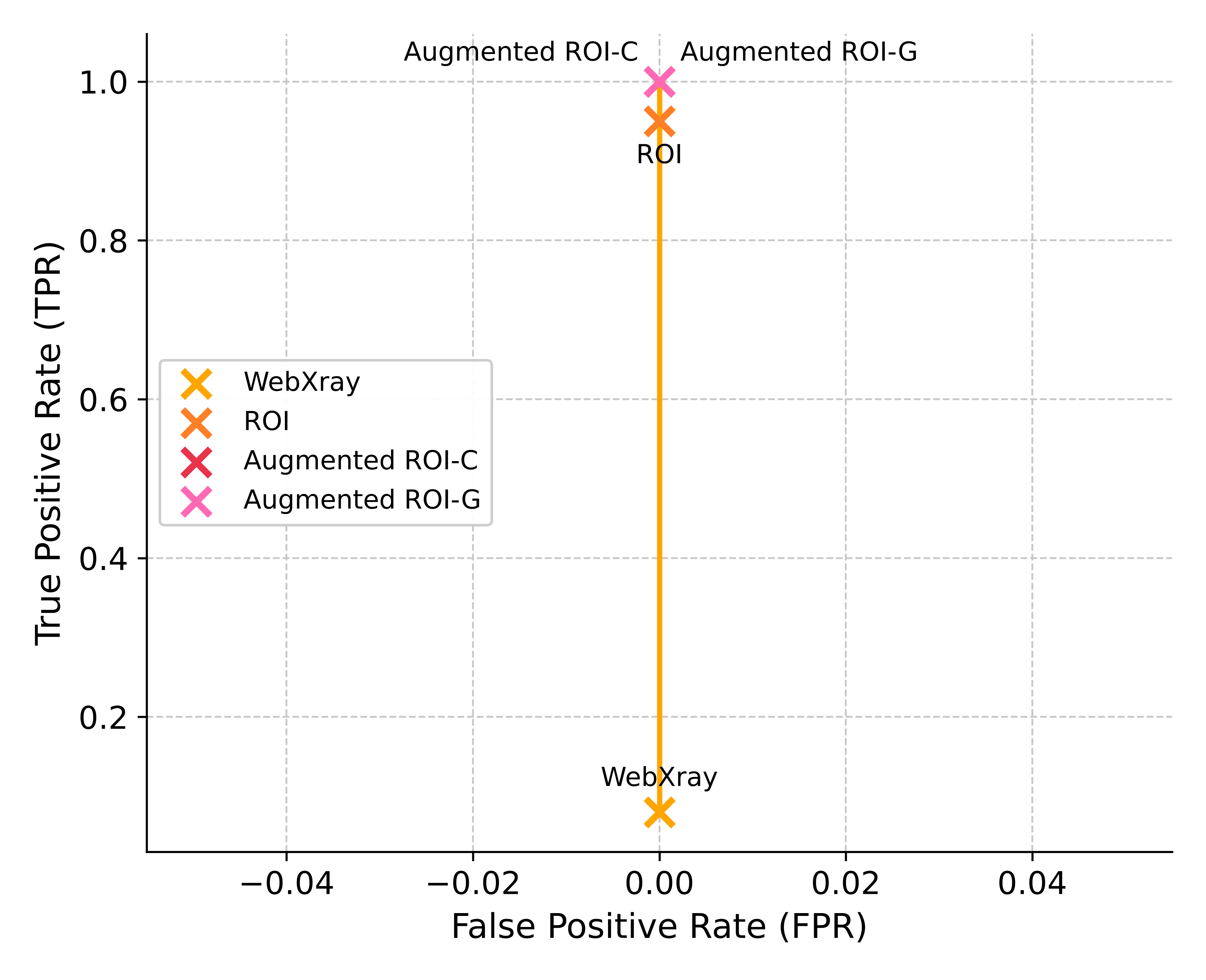}
\caption{ROC Curve for Fortune500 Dataset}
\label{fig:roc_fortune}
\end{figure}

The ROC curves in Figures~\ref{fig:roc_pii} and~\ref{fig:roc_fortune} clearly show the trade-offs between sensitivity and specificity among the different tools. Tools like Proposed ROI-C and Proposed ROI-G, which manage to maximise true positives while minimising false positives, are generally more desirable for precise text analysis and owner extraction tasks.

\subsection{Comparison of GPT-4o-mini and Gemini-1.5-flash}
\label{sec:results-llms}
The results offer valuable insights into the effectiveness of ChatGPT API and Gemini API in text analysis tasks. By comparing the performance metrics of ChatGPT API (Proposed ROI-C) and Gemini API (Proposed ROI-G) on the PII\_Receivers\_1 and Fortune500 datasets, the analysis reveals key strengths of each model. Although both models perform exceptionally well, their unique advantages make them suitable for different applications. \\
\textbf{On the PII\_Receivers\_1 dataset,}both ChatGPT API (Proposed ROI-C) and Gemini API (Proposed ROI-G) demonstrate strong overall performance across key metrics, though subtle differences highlight the strengths of each model. ChatGPT API exhibits a slightly higher precision rate (91.67\%) compared to Gemini API (84.85\%), indicating that it produces fewer false positives and is more precise in correctly identifying instances. This makes the ChatGPT API particularly useful in scenarios where minimizing false positives is crucial, such as in privacy-sensitive environments. In terms of recall, both models perform nearly identically, with ChatGPT API achieving a recall of 98.88\% and Gemini API closely following with 98.82\%. This shows that both models are highly effective at identifying true positive instances, ensuring comprehensive analysis. When comparing accuracy, ChatGPT API outperforms Gemini API slightly (90.72\% vs. 84.00\%), suggesting that ChatGPT API is more reliable overall, with fewer errors in its predictions. This makes the ChatGPT API a stronger candidate for applications that demand consistent and dependable performance. Lastly, the ChatGPT API also holds an advantage in the F1-Score, achieving 95.14\% compared to Gemini’s API at 91.30\%. This higher F1-Score indicates that the ChatGPT API strikes a better balance between precision and recall, making it the more balanced tool for tasks where both thorough detection and minimal false positives are critical \\.

\textbf{On the Fortune500 dataset,}both ChatGPT API (Proposed ROI-C) and Gemini (Proposed ROI-G) deliver outstanding performance, achieving perfect scores of 100\% across all key metrics: Precision, Recall, Accuracy, and F1-Score. This indicates that both models are equally effective in identifying all positive instances without any false positives or false negatives, making them highly reliable for handling structured and well-known domains like those in the Fortune500 dataset.

\subsection{Multilingual Domain Owner Identification}
\label{sec:results-multilingual}
The Proposed ROI tool proposed a new solution that addresses a challenge unsolved by previous tools: identifying the owners of non-English websites. This contribution was made possible by LLMs, carefully crafted prompts, and appropriate parameter tuning. Cross-validation was conducted on the 5\_Languages dataset to identify TP, FP, FN and TN, as shown in Table \ref{tab:confusion-values}, and the performance metrics were calculated accordingly. The tables below present the performance results of Proposed ROI when applied to five languages: Spanish, German, Russian, Japanese, and French.

\begin{table}[H]
\centering
\caption{5\_Languages dataset values for Proposed ROI-C and Proposed ROI-G}
\label{tab:confusion-values}
\footnotesize
\renewcommand{\arraystretch}{1.3}
\begin{tabular*}{\columnwidth}{@{\extracolsep{\fill}}|l|c|c|c|c|c|c|c|c|@{}}
\hline
 & \multicolumn{4}{c|}{\textbf{Proposed ROI-C}} & \multicolumn{4}{c|}{\textbf{Proposed ROI-G}} \\ \cline{2-9}
\textbf{Language} & \textbf{TP} & \textbf{FP} & \textbf{FN} & \textbf{TN} & \textbf{TP} & \textbf{FP} & \textbf{FN} & \textbf{TN} \\ \hline
Spanish  & 20 & 0 & 0 & 0 & 19 & 1 & 0 & 0 \\ \hline
German   & 19 & 1 & 0 & 0 & 19 & 1 & 0 & 0 \\ \hline
Russian  & 20 & 0 & 0 & 0 & 20 & 0 & 0 & 0 \\ \hline
Japanese & 20 & 0 & 0 & 0 & 20 & 0 & 0 & 0 \\ \hline
French   & 19 & 1 & 0 & 0 & 19 & 1 & 0 & 0 \\ \hline
\end{tabular*}
\end{table}

To the best of our knowledge, this study presents the first effective multilingual domain owner identifier that leverages LLMs to analyse non-English websites. As shown in Table~\ref{tab:roi-c-performance}, the proposed ROI-C achieved 100.00\% precision, recall, accuracy, and F1-score for Spanish, Russian, and Japanese. For German and French, it achieved 95.00\% precision and accuracy and an F1-score of 97.44\%. As shown in Table~\ref{tab:roi-g-performance}, Proposed ROI-G achieved 100.00\% on all metrics for Russian and Japanese, and 95.00\% precision and accuracy with an F1-score of 97.44\% for Spanish, German, and French. The two tools therefore performed identically on four of the five languages and differed only on Spanish.

\begin{table}[H]
\centering
\caption{Proposed ROI-C Dataset Performance Metrics (5\_Languages)}
\label{tab:roi-c-performance}
\footnotesize
\renewcommand{\arraystretch}{1.3}
\begin{tabular*}{\columnwidth}{@{\extracolsep{\fill}}|l|c|c|c|c|@{}}
\hline
\textbf{Language} & \textbf{Precision} & \textbf{Recall} & \textbf{Accuracy} & \textbf{F1-Score} \\ \hline
Spanish  & 100.00\% & 100.00\% & 100.00\% & 100.00\% \\ \hline
German   & 95.00\%  & 100.00\% & 95.00\%  & 97.44\%  \\ \hline
Russian  & 100.00\% & 100.00\% & 100.00\% & 100.00\% \\ \hline
Japanese & 100.00\% & 100.00\% & 100.00\% & 100.00\% \\ \hline
French   & 95.00\%  & 100.00\% & 95.00\%  & 97.44\%  \\ \hline
\end{tabular*}
\end{table}

\begin{table}[H]
\centering
\caption{Proposed ROI-G Dataset Performance Metrics (5\_Languages)}
\label{tab:roi-g-performance}
\footnotesize
\renewcommand{\arraystretch}{1.3}
\begin{tabular*}{\columnwidth}{@{\extracolsep{\fill}}|l|c|c|c|c|@{}}
\hline
\textbf{Language} & \textbf{Precision} & \textbf{Recall} & \textbf{Accuracy} & \textbf{F1-Score} \\ \hline
Spanish  & 95.00\%  & 100.00\% & 95.00\%  & 97.44\%  \\ \hline
German   & 95.00\%  & 100.00\% & 95.00\%  & 97.44\%  \\ \hline
Russian  & 100.00\% & 100.00\% & 100.00\% & 100.00\% \\ \hline
Japanese & 100.00\% & 100.00\% & 100.00\% & 100.00\% \\ \hline
French   & 95.00\%  & 100.00\% & 95.00\%  & 97.44\%  \\ \hline
\end{tabular*}
\end{table}

Table~\ref{tab:llm-evaluation-comparison} presents a comparison of the performance metrics for LLM-based tools. Proposed ROI-C achieves slightly better overall results with 98.00\% precision and accuracy, and a 98.99\% F1-Score, compared to Proposed ROI-G, which has a precision and accuracy of 97.00\% and an F1-Score of 98.48\%. The recall for both tools remains at 100.00\%, showcasing their ability to accurately identify all relevant domains across the different languages. These results highlight the slight advantage of Proposed ROI-C in terms of precision and accuracy, though both models demonstrate exceptional performance in multilingual domain identification.

\begin{table}[H]
\centering
\caption{LLM Evaluation Metrics Comparison (5\_Languages)}
\label{tab:llm-evaluation-comparison}
\footnotesize
\renewcommand{\arraystretch}{1.3}
\begin{tabular*}{\columnwidth}{@{\extracolsep{\fill}}|l|c|c|c|c|@{}}
\hline
\textbf{Tool} & \textbf{Precision} & \textbf{Recall} & \textbf{Accuracy} & \textbf{F1-Score} \\ \hline
Proposed ROI-C & 98.00\% & 100.00\% & 98.00\% & 98.99\% \\ \hline
Proposed ROI-G & 97.00\% & 100.00\% & 97.00\% & 98.48\% \\ \hline
\end{tabular*}
\end{table}





\section{Discussion and Evaluation}
 \label{sec:discussion}
The findings reveal that the proposed ROI tool significantly outperforms existing methods for domain owner identification, especially when applied to both English and non-English websites. The integration of modules such as the Website's Text Extractor and the LLM-Based Text Analyser and Owner Identifier has proven to be highly effective. These modules enable the tool to capture a broader range of text that contains valuable ownership information, and the use of LLMs such as  ChatGPT API and Gemini API provides robust text analysis and extraction capabilities. Through extensive cross-validation, it was found that the proposed tool, in both versions (Proposed ROI-C and Proposed ROI-G), consistently delivers superior performance across key metrics like precision, recall, accuracy, and F1-Score.  Notably, under identical settings in section \ref{sec:parameters}, Proposed ROI-C exhibited slightly higher precision and accuracy than Proposed ROI-G, making it particularly effective at minimising false positives and ensuring reliable owner identification. These results validate the effectiveness of the proposed tool in addressing the challenges faced by traditional domain owner identification tools such as WebXray and ROI, which struggle to maintain high recall and accuracy.

Proposed ROI further broadens the scope of domain owner identification by supporting the analysis of domains in languages other than English, marking a significant advancement in multilingual domain analysis. The Multilingual Domain Owner Identifier, a module within Proposed ROI, leverages LLMs to accurately analyse domains in languages such as Spanish, German, Russian, Japanese, and French. Performance metrics across these languages demonstrate near-perfect precision, recall, accuracy, and F1-Score for both Proposed ROI-C and Proposed ROI-G, with slight variations in performance. This demonstrates the tool's ability to operate effectively across different linguistic environments, addressing a key limitation of existing solutions, which are largely restricted to English-language content. The strong performance of Proposed ROI across multiple languages demonstrates the benefits of combining LLMs with carefully designed prompts. This approach improves the tool's ability to identify domain owners across different linguistic contexts and makes it a practical and scalable solution for use in a global setting.

\begin{table}[htbp]
\centering
\caption{Accuracy of State-of-the-Art Domain Owner Identification Tools}
\label{tab:domain_identification_accuracy}
\begin{tabular}{|l|c|}
\hline
\textbf{Tool} & \textbf{Accuracy} \\ 
\hline
SSL Certificate Inspection & 20\% \\ 
WHOIS Consultation & 30\% \\ 
Privacy Policy Analyser & 56\% \\ 
WebXray & 21.00\% \\ 
ROI & 67.00\% \\ 
Proposed ROI-C & 90.72\% \\ 
Proposed ROI-G & 84.00\% \\ 
\hline
\end{tabular}
\end{table}

\subsection{Comparison with Existing Tools}
\label{sec:comparison}
To ensure a rigorous and equitable comparison between contemporary tools and the newly proposed Proposed ROI, this study builds upon the research conducted by \citep{rodriguez2023roi_dataset}. Rodrígue'z work offers an exhaustive comparison of traditional domain ownership identification methods, including WHOIS Service, SSL Certification, and Privacy Policy Analysis as shown in Table~\ref{tab:owner_techniques}, and introduces an integrated approach combining WHOIS Service and Privacy Policy Analysis into a single ROI tool. This study further compares the ROI with the WebXray tool using two distinct datasets: the Fortune 500 Dataset, featuring 100 domains from globally recognised companies, and the PII\_Receivers\_1 Dataset, which includes a randomly collected broader sample of less prominent websites. Each domain within these datasets was manually annotated with the correct owner, and these annotations were used to evaluate the ROI's performance by assessing precision, recall, accuracy, and F1-score.\par
In this proposed work, these same datasets were employed to evaluate the Proposed-ROI tool, calculating performance metrics and comparing them with those previously gathered from existing tools. A notable limitation of earlier tools is their inefficacy in identifying owners of non-English domain names. Addressing this, the current study leverages the adaptability of LLMs with refined prompt engineering to enhance functionality across different languages. To validate this feature, a specialised dataset, referred to as the 5\_Languages dataset, was compiled. This dataset comprises non-English websites and was collected by identifying the top languages used online—Spanish, German, Russian, Japanese, and French. Twenty websites per language were selected for analysis. The Proposed-ROI tool was then applied to these websites to ascertain the four performance metrics, with additional analysis conducted separately for each language to deepen understanding of how LLMs interpret content across different linguistic contexts.


\begin{table}[H]
\centering
\caption{Comparison of Owner Identification Techniques (Rodríguez et al., 2023)}
\label{tab:owner_techniques}
\footnotesize
\renewcommand{\arraystretch}{1.2}
\setlength{\tabcolsep}{3pt}
\begin{tabular}{|l|c|c|c|c|}
\hline
\textbf{Technique} & \textbf{Precision} & \textbf{Recall} & \textbf{Accuracy} & \textbf{F1-Score} \\ \hline
SSL Certificate Inspection & 66.67\% & 22.23\% & 20\% & 33.34\% \\ \hline
WHOIS Consultation & 94.87\% & 37.75\% & 30\% & 54.01\% \\ \hline
Privacy Policy Analyser & 93.34\% & 58.33\% & 56\% & 71.79\% \\ \hline
\end{tabular}
\end{table}

\subsection{Limitations}
\label{sec:limitations}
While the proposed methodology presents notable improvements in identifying domain ownership, several limitations were recognised throughout the research:
\begin{enumerate}
    \item \textbf{Data Collection Constraints:}
    \begin{itemize}
        \item[$\circ$] The Proposed-ROI tool included only HTTPS websites for security and ethical compliance, excluding HTTP websites, which may have limited data coverage.
    \end{itemize}

    \item \textbf{Web Scraping Limitations:}
    \begin{itemize}
        \item[$\circ$] The scraping process complied with website policies and limited requests to avoid server overload and DoS risks, which may have restricted data collection depth.

        \item[$\circ$] CAPTCHA restrictions led to alternative methods, including second-level domain (SLD) analysis or leveraging the internal knowledge of LLMs. As a result, data collection on some websites may have been incomplete.
    \end{itemize}
\item \textbf{Model configuration:}
\begin{itemize}
  \item[$\circ$] Proposed ROI-C and Proposed ROI-G were run with different sampling settings (temperature 0 and 1, respectively), so the comparison between the two models should be interpreted with caution. Even at a temperature of 0, LLM outputs are not fully consistent across runs~\citep{rodriguez2024llm_a}.
  \item[$\circ$] Gemini-1.5-flash has since been discontinued, so the Gemini API results cannot be reproduced exactly.
  \item[$\circ$] The multilingual dataset contains 20 domains per language, so per-language results should be read as indicative.
\end{itemize}

    \item \textbf{LLM Constraints:}
    \begin{itemize}
        \item[$\circ$] LLMs ( ChatGPT API, Gemini API) may have struggled to interpret complex or poorly written privacy policies, particularly in non-English languages, depending on their training data and ability to handle linguistic nuances.

        \item[$\circ$] Limitations such as token input/output capacity, pricing, and the dynamic nature of the models (which may require code adjustments over time) also impacted performance.

        \item[$\circ$] Rapid development in LLM APIs required code adjustments.
    \end{itemize}

    \item \textbf{Dynamic Domain Challenges:}
    \begin{itemize}
        \item[$\circ$] Dynamic websites and frequently changing domain ownership required re-annotation, complicating data collection.
    \end{itemize}
\end{enumerate}

These limitations highlight the complexities of conducting large-scale automated domain ownership identification while maintaining data security and ethical standards. Despite these challenges, this research provides a significant advancement over prior methodologies.

\section{Conclusion and Future Work}
\label{sec:conclusion}

\subsection{Conclusion}

In conclusion, LLMs are revolutionising various industries by performing tasks that range from text classification and analysis to privacy policy evaluation. Their ability to learn from minimal examples, adapt to specific tasks, and offer cost-effective solutions is changing the landscape of how complex, text-based tasks are handled. As these models continue to evolve, their potential to solve increasingly specialised problems with remarkable accuracy and efficiency will only grow, marking a new era in artificial intelligence and machine learning.
The ROI tool is a recent method designed to identify the data controller of a domain by integrating WHOIS data with NLP techniques, specifically utilising SVM for analysis. It has demonstrated an accuracy rate of 67\%.
Despite its successes, ROI faces significant challenges. One major issue is the inconsistent and often incomplete data provided by WHOIS records, especially when domains use privacy protection services that obscure the owner's information. Additionally, the use of NLP in the privacy policy analysis component presents challenges related to training data and accuracy. Privacy policies themselves vary widely in format, language, and detail, often lacking explicit mention of the data controller or using vague language that automated tools struggle to interpret accurately. This variability complicates the SVM model's ability to make accurate classifications. Moreover, ROI is currently optimised only for English-language privacy policies, which limits its applicability in non-English-speaking regions. As a result, further enhancements are necessary, particularly in refining the privacy analysis process, to improve ROI’s overall accuracy.

\subsection{Future Work}
\label{sec:future-work}
The Proposed ROI is a groundbreaking tool in the privacy field, addressing the limitations of previous tools while providing valuable insights into the performance of different LLMs in text analysis tasks. Nevertheless, there are additional features that could be implemented to transform it into a fully standalone tool capable of operating at scale. Future work will focus on enhancing the capabilities of the Proposed ROI tool by integrating it with systems that identify and analyse third-party domains. This integration would allow the tool not only to capture and determine the ownership of domains but also to track and document the recipients of user data. By evaluating whether these recipients are mentioned in an organisation's privacy policy, the tool could provide valuable indicators of GDPR compliance. This functionality would be particularly useful for organisations seeking to ensure their digital systems and services adhere to privacy regulations, thereby enhancing trust and transparency.
Additionally, developing a comprehensive search platform feature for developers. This platform would serve as a resource for identifying third-party services used within their applications, offering insights into the privacy implications of these integrations. By providing developers with detailed information on third-party domains, including their compliance status and data handling practices, the tool would support more informed decision-making in the development process.
To align these enhancements with the broader goals of AI alignment and mechanistic interpretability, the future iterations will focus on making the tool's decision-making processes more transparent and interpretable. By doing so, the future work will contribute to the privacy engineering community's efforts in automating the assessment of digital systems, ensuring that these systems are not only effective but also aligned with ethical standards and regulatory requirements. This approach will help bridge the gap between automated tools and human-centric privacy assurances, fostering a more secure and trustworthy digital environment.

\bibliographystyle{elsarticle-harv} 
\bibliography{example.bib}

\end{document}